\documentclass[letterpaper,twocolumn,10pt]{article}
\usepackage{usenix2019_v3}   %

\usepackage{graphicx}
\usepackage{array}
\usepackage{booktabs}
\usepackage{xspace}
\usepackage{amsmath}
\usepackage{pifont}
\usepackage{tikz}
\usepackage{algorithm}
\usepackage{algpseudocode}

\makeatletter
\def\@maketitle{\newpage
 \vspace*{-0.2in}
 \begin{center}%
  {\Large\bf \@title \par}%
  \vskip 0.15in
  {\large\it
   \lineskip .5em
   \begin{tabular}[t]{c}\@author
   \end{tabular}\par}%
 \end{center}%
 \par
 \vskip 0.15in
}
\makeatother

\microtypecontext{spacing=nonfrench}

\newcommand{\tool}{Everett\xspace}

\definecolor{javared}{rgb}{0.6,0,0} %
\definecolor{javagreen}{rgb}{0.25,0.5,0.35} %
\definecolor{javapurple}{rgb}{0.5,0,0.35} %
\definecolor{javadocblue}{rgb}{0.25,0.35,0.75} %

\newcommand{\MyPara}[1]{\vspace{-.5mm}\noindent\textbf{#1}~}

\newcommand{\captionfonts}{\small}

\makeatletter  %
\long\def\@makecaption#1#2{%
  \vskip\abovecaptionskip
  \sbox\@tempboxa{{\captionfonts #1: #2}}%
  \ifdim \wd\@tempboxa >\hsize
    {\captionfonts #1: #2\par}
  \else
    \hbox to\hsize{\hfil\box\@tempboxa\hfil}%
  \fi
  \vskip\belowcaptionskip}
\makeatother   %

\newcommand{\squishlistree}{
   \begin{list}{$\bullet$}
    { \setlength{\itemsep}{0pt}      \setlength{\parsep}{0pt}
      \setlength{\topsep}{3pt}       \setlength{\partopsep}{0pt}
      \setlength{\leftmargin}{1em} \setlength{\labelwidth}{1em}
      \setlength{\labelsep}{0.5em} } }

\newcommand{\squishlisttwo}{
   \begin{list}{$\bullet$}
    { \setlength{\itemsep}{0pt}    \setlength{\parsep}{0pt}
      \setlength{\topsep}{0pt}     \setlength{\partopsep}{0pt}
      \setlength{\leftmargin}{2em} \setlength{\labelwidth}{1.5em}   
      \setlength{\labelsep}{0.5em} } }

\newcommand{\eg}{\hbox{\emph{e.g.}}\xspace}

\makeatletter
\newcommand*{\circled}{\@ifstar\circledstar\circlednostar}
\makeatother
 
\newcommand*\circledstar[1]{%
   \tikz[baseline=(C.base)]
     \node[%
       fill=black!20,
       circle,
       minimum size=1em,
       text=black,
       font=\footnotesize,
       inner sep=0.3pt
     ](C) {#1};%
}
\newcommand*\circlednostar[1]{%
   \tikz[baseline=(C.base) - .6em]
     \node[%
       fill=black,
       text=white,
       circle,
       minimum size=.8em,
       font={\bf \footnotesize},
       inner sep=0.2pt
     ](C) {#1};%
}

\renewcommand{\textfraction}{.01}

\makeatletter
\def\section{\@startsection{section}{1}{\z@}{-2.4ex plus -0.6ex minus -.2ex}{1.4ex plus .2ex}{\reset@font\large\bf}}
\renewcommand\subsection{\@startsection{subsection}{2}{\z@}{-2.0ex plus -.5ex minus -.2ex}{1.0ex plus .2ex}{\normalfont\large\bfseries}}
\renewcommand\subsubsection{\@startsection{subsubsection}{3}{\z@}{-1.6ex plus -.4ex minus -.2ex}{0.6ex plus .1ex}{\normalfont\normalsize\bfseries}}
\makeatother
\usepackage{enumitem}
\setlist{itemsep=1pt,topsep=2pt,parsep=0pt,partopsep=0pt}

\begin{document}

\date{}

\title{\Large \bf \tool: Exact and Efficient State Restoration for \\ Branching Exploration in Video World Models}

\author{
{\rm Jinyuan Zhang$^{1,*}$ \quad Shan Yu$^{1,*}$ \quad Xiukun Huang$^{2}$ \quad Wei Liu$^{3}$ \quad Yang Wang$^{4}$ \quad Kai Chen$^{3}$}\\
{\rm Jiangang Kong$^{3}$ \quad Wei Zhou$^{3}$ \quad Yifeng Qian$^{3}$ \quad Harry Xu$^{1}$ \quad Junyi Shu$^{1}$}\\[0.4em]
$^{1}$UCLA \quad $^{2}$DiDi Research America \quad $^{3}$DiDi Global \quad $^{4}$Intel Corporation\\
{\normalsize $^{*}$Equal contribution}
}

\maketitle

\begin{abstract}

Generative video models are rapidly evolving towards world models 
that serve as learned simulators for self-driving, robotics, and gameplay. Unlike linear video streaming, these workloads execute non-linearly: they repeatedly roll back to arbitrary past states to evaluate alternative actions from the exact same world state. Existing video serving systems assume forward-only rolling key-value (KV) windows and force a three-way trade-off: retaining historical KV caches exhausts memory within seconds of video, replaying from the root or periodic checkpoints incurs latency that scales with history depth, and approximate compaction or re-encoding introduces compounding drift. 

We present \tool, an inference system that provides bitwise-exact rollback to any historical chunk boundary with restoration latency and per-chunk storage independent of history length. 
Our key insight is that while KV dependencies chain back to the root at chunk granularity, inspecting them at model-layer granularity exposes a dependency triangle whose span is fixed by model depth and window size and whose base is a single compact input tensor per chunk.
\tool logs this minimal input for every committed chunk and adaptively materializes intermediate hidden states across memory tiers to accelerate common rewinds without weakening the worst-case bound. It further exposes a point-and-branch API with explicit liveness control and dynamically schedules malleable, deduplicated replay plans alongside forward generation on shared GPUs. Across game exploration, driving safety testing, and robot manipulation on three model families, \tool preserves bitwise-exact restoration while lowering the mean time to first frame (TTFF) by up to 11$\times$ and keeping 24--1,441$\times$ more video history restorable than the baselines.
\end{abstract}

\section{Introduction}
\label{sec:intro}

Generative video models are increasingly used as \emph{world models}: learned simulators that take an action at each step and generate the next video chunk as the environment's visual response~\cite{valevski2025gamengen,deepmind2025genie3,matrixgame2025,sun2025worldplay}.
Recent models run fast enough for real-time simulation~\cite{yin2025causvid,huang2025selfforcing}, making them a practical substrate where real-world interaction is costly, slow, or unsafe. Both academic studies and industry deployments now use world models for autonomous-driving safety validation~\cite{russell2025gaia,waymo2026worldmodel}, embodied robotic policy learning~\cite{yang2023unisim,onex2026worldmodel}, and interactive gameplay~\cite{bruce2024genie,google2026projectgenie}.

\begin{figure}[t]
  \centering
  \includegraphics[width=\linewidth]{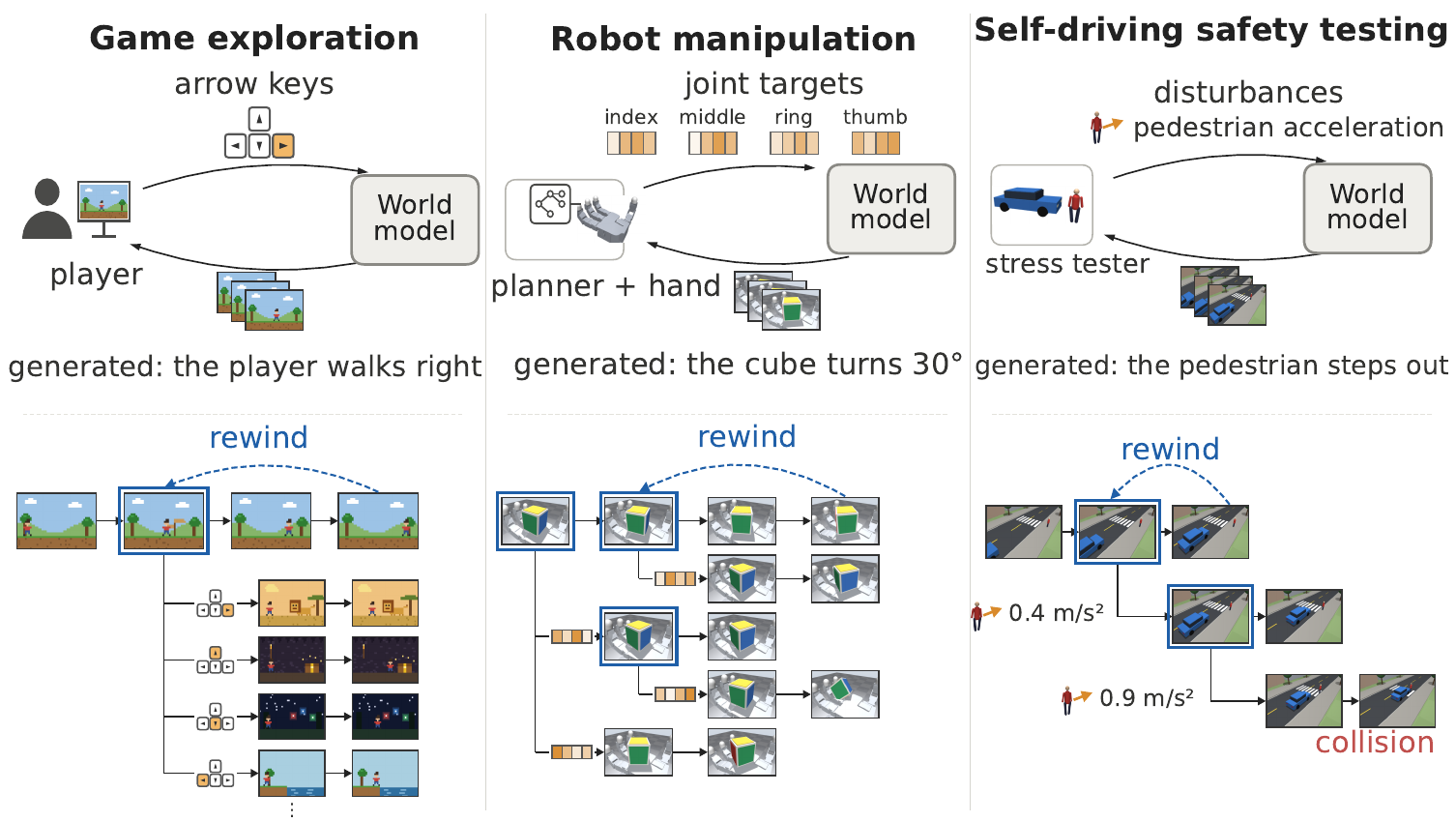}
  \vspace{-1.5em}
  \caption{Use cases of rollbacks with autoregressive world models.}
  \vspace{-0.5em}
  \label{fig:app-n-trace}
\end{figure}

Exploring alternative futures turns simulation into a \emph{non-linear execution} workload. Driving safety validators perturb a shared traffic scenario to uncover failures~\cite{ast}, robotic planners compare competing manipulation strategies from the same initial state~\cite{jacta,du2023vlp}, and game-playing agents revisit archived states to discover new actions~\cite{ecoffet2021first}. Rather than extending a single linear stream, these applications repeatedly restore past states (\emph{rollback}) and branch along alternative trajectories, using the outcomes observed from each state to decide where to roll back and which action to try next. This process organizes simulation into a tree of shared histories and divergent futures. Exploration algorithms use rollback freely because they were built atop conventional simulators~\cite{mujoco2026simulation,ale2026cloneState} or compact latent models~\cite{hafner2025dreamer}, where saving and restoring state is a cheap memory copy whose cost is independent of history length.

Transformer-based world models break this cost model. Instead of a compact state vector, a world model's state is a rolling key-value (KV) window spanning every transformer layer. This state is massive: a 480p world model (\eg, Wan-14B) writes 5.1~GB of KV tensors per second of video, exhausting an 80~GB GPU in roughly 15~seconds even without model weights. To sustain long streams within GPU memory, existing serving systems retain only a bounded KV window and evict older entries as generation advances~\cite{huang2025selfforcing,streamdiffusionv2}. Under non-linear execution, however, any evicted KV window may be needed again to start a new branch. Rolling back to it exposes a dual bottleneck: retaining past KV windows is prohibitive in memory, while rebuilding an evicted window naively forces replay over preceding chunks because each window attends to the one before it. Rollback, once an inexpensive simulator primitive, thus becomes a central memory and computation bottleneck.

\MyPara{State of the art.} Existing approaches to historical state management trade off storage cost, restoration latency, and state exactness. 
\emph{(i) Full KV retention} preserves historical KV tensors in GPU memory or offloads them to host memory and SSDs, enabling exact state restoration through direct retrieval~\cite{jiang2026turboserve,anon2026worldmove,anon2026worldkv,anon2026slackserve}. However, its storage grows with the retained history at the native KV footprint: in our Wan-1.3B configuration, each chunk writes 823 MiB of KV entries (\S\ref{sec:bg-compare}). Even for a single trajectory, full KV retention on Wan-14B exhausts an 80 GB A100 GPU in roughly 15 seconds of generated video~\cite{anon2026worldmove}.
 \emph{(ii) Recomputation} reduces storage consumption by reconstructing evicted KV tensors on demand. However, causal dependencies across autoregressive video chunks require sequential replay from an available checkpoint, incurring $\mathcal{O}(L)$ restoration latency for a replay distance of $L$ chunks. This redundant computation lies on the critical path of exploration: with the Montezuma trace, restoring the median target takes about 210 seconds before a continuation of at most nine chunks (Figure~\ref{fig:moti-latency}). Periodic checkpointing trades these costs against each other, with denser checkpoints consuming more storage and sparser checkpoints requiring longer replay.
\emph{(iii) Approximate reconstruction} reduces storage and restoration costs by reconstructing approximate KV windows from compacted tensors~\cite{reelcache} or recent latents~\cite{yang2025longlive,sun2025worldplay}, sacrificing state exactness. This loss may be tolerable for perceptual video generation, but exploration algorithms rely on observing the exact state at the time of the restoration. An approximate restoration instead lands in a slightly different state, from which every subsequent chunk is generated. Even when the original actions and noise are repeated, the resulting video deviates from the original by 87–164\% of the deviation that a different action would cause (\S\ref{sec:eval-exact}). Because the algorithm is unaware that the state has changed, it attributes this deviation to the action it chose, and the rollback error can turn into a decision error. In driving safety testing, for example, a collision caused by the restoration can be mistaken for a failure triggered by the tested perturbation, and the search then builds on a false conclusion. Rollback for exploration must therefore be deterministic: returning to the same point must always yield the same state.

\MyPara{Key insight.}
Existing systems treat each chunk's multi-layer KV state as an opaque unit, which makes autoregressive generation appear as an unbounded chain of dependencies: rebuilding chunk $t$'s KV window requires chunk $t-1$, which requires $t-2$, all the way back to the root. Our key insight is that \emph{opening this black box and tracing KV dependencies at layer granularity breaks the temporal chain and bounds it by model depth.} Inside the model, a chunk's KV entries at layer $j$ are derived from layer $j-1$ across its rolling window, so every step backward in time simultaneously steps down one layer. The recursion therefore hits the first layer and stops, where KV entries depend solely on each chunk's own input tensor. As a result, any historical KV window, no matter how deep in the history, rests on a fixed triangle of layer evaluations whose span is determined by model depth and window size rather than history length (\S\ref{sec:design}). This hidden structure reveals that bulky multi-layer KV windows are merely materialized views of a far more compact underlying state. Preserving only this per-chunk input tensor, which we call a \emph{lineage anchor}, takes 0.57\,MiB per chunk on Wan-1.3B, a 1,440$\times$ reduction from 823\,MiB of materialized KV tensors. Replaying the bounded triangle from these anchors transforms rollback from a history-dependent replay problem into an architecture-bounded reconstruction problem, simultaneously achieving compact storage, bounded latency, and bitwise-exact restoration.

\MyPara{\tool.}
Building on this insight, we design \tool, an inference system that makes non-linear execution a first-class capability of autoregressive world models (\S\ref{sec:design}). \tool exposes a minimal interface of three primitives (\texttt{step}, \texttt{rewind}, and \texttt{release}) that decouples the logical lineage of simulation trajectories from the physical materialization of their KV states (\S\ref{sec:frontend}). Under the hood, \tool logs a compact lineage anchor for every generated chunk, manages a tiered cache of intermediate states across GPU memory, host memory, and SSD, and dynamically co-schedules replay with forward generation on a shared pool of GPUs.

Realizing this design requires overcoming two major challenges. The first challenge is \emph{how to accelerate common-case rollbacks across diverse reuse patterns without overflowing memory or weakening the worst-case bound}. Although replaying a full dependency triangle from lineage anchors bounds worst-case latency, doing so on every rollback remains costly when exploration algorithms roll back every few chunks, averaging only four new chunks per rollback in Go-Explore on Montezuma's Revenge~\cite{ecoffet2021first} and Jacta~\cite{jacta} (\S\ref{sec:bg-characterization}). Retaining full KV windows is infeasible when applications keep tens of thousands of historical states live, yet reuse patterns pull in opposite directions across workloads: 95\% of rollbacks revisit previously requested states in Montezuma, compared to virtually 0\% in AST~\cite{ast}. A caching policy tailored to hot states fails on one-shot exploration, while evicting state naively risks losing restorable history.

To address this challenge, \tool organizes historical state into a tiered hierarchy tracked by a version tree (\S\ref{sec:state}). Lineage anchors serve as a non-evictable floor guaranteeing that every live point remains restorable, while two intermediate caches built atop them accelerate common rollbacks: strided \emph{hidden states} saved every $r$ layers slice the dependency triangle into independent, parallelizable sub-triangles to speed up any point uniformly, and lazily retained \emph{window snapshots} preserve the per-layer inputs of previously restored windows at half of a KV window's footprint to accelerate hot targets. As history outgrows memory, \tool prioritizes coverage over per-point speed, demoting caches from host memory to SSD and widening $r$ under pressure while reclaiming obsolete anchors once \texttt{release} signals that no live descendant depends on them.

The second challenge is \emph{how to co-schedule bursty rollbacks with ongoing forward generation on a shared GPU pool without breaking determinism}. Exploration workloads issue concurrent rollback bursts (up to 100 targets at once in Montezuma) that abruptly shift cluster demand between restoration and generation. Moreover, the two phases form a tight feedback loop in which every completed rollback immediately spawns new generation work competing for the same GPUs. Statically partitioning GPUs leaves devices idle as load swings, while naively serving rollbacks first-come first-served stalls short restorations behind long ones and duplicates work when concurrent requests target the same point.

To address this challenge, \tool co-designs replay execution with a shared-pool scheduler that turns elastic restoration into a shock absorber for generation (\S\ref{sec:sched}). Crucially, the tiered state from Challenge~1 directly unlocks parallelism: \tool partitions each replay plan along its dependency structure, dispatching independent hidden-state sub-triangles across GPUs with zero inter-GPU communication and falling back to direct GPU-to-GPU boundary exchange only when replaying from raw lineage anchors. Because these partitions reproduce identical outputs across GPU counts, the scheduler can fluidly redivide the pool at rewind boundaries: it reserves GPUs for active and imminent generation so running branches never stall, lends all remaining GPUs to absorb rollback bursts, deduplicates shared targets within a batch (collapsing 100 Montezuma requests into 73 unique restorations), and returns GPUs to the pool the instant compute completes by offloading state-installation bookkeeping.

\MyPara{Results.} We evaluate \tool on eight A100 GPUs using traces from three representative exploration workloads (game exploration, driving safety testing, and robot manipulation) and three models (Wan-1.3B, LongLive-1.3B, and Cosmos3-Nano). On Wan-1.3B, \tool achieves a $1.2$--$11\times$ speedup in mean time to first frame (TTFF) after rollback over the fastest baseline for each workload, while restoring every state bit for bit, with gains extending to the other two models. Across rollback depths, \tool maintains a mean TTFF below 3\,s, whereas that of recomputation increases by $26\times$. Even with a $16\times$ smaller storage budget, \tool remains $6.5\times$ faster than the fastest baseline on game exploration and $14\times$ faster than the fastest exact baseline on driving safety testing. Under the same storage budget as the baselines, \tool retains 681 hours of restorable video, $24$--$1{,}441\times$ more than the baselines.

\section{Background \& Motivation}
\label{sec:background}

This section first describes how autoregressive video world models generate video and why their state is large (\S\ref{sec:bg-model}), then how exploration applications use these models through non-linear execution (\S\ref{sec:bg-workload}). It then characterizes this execution with traces of three published algorithms (\S\ref{sec:bg-characterization}) and explains why existing approaches to state management fall short (\S\ref{sec:bg-compare}).

\begin{figure}[t]
  \centering
  \includegraphics[width=\linewidth]{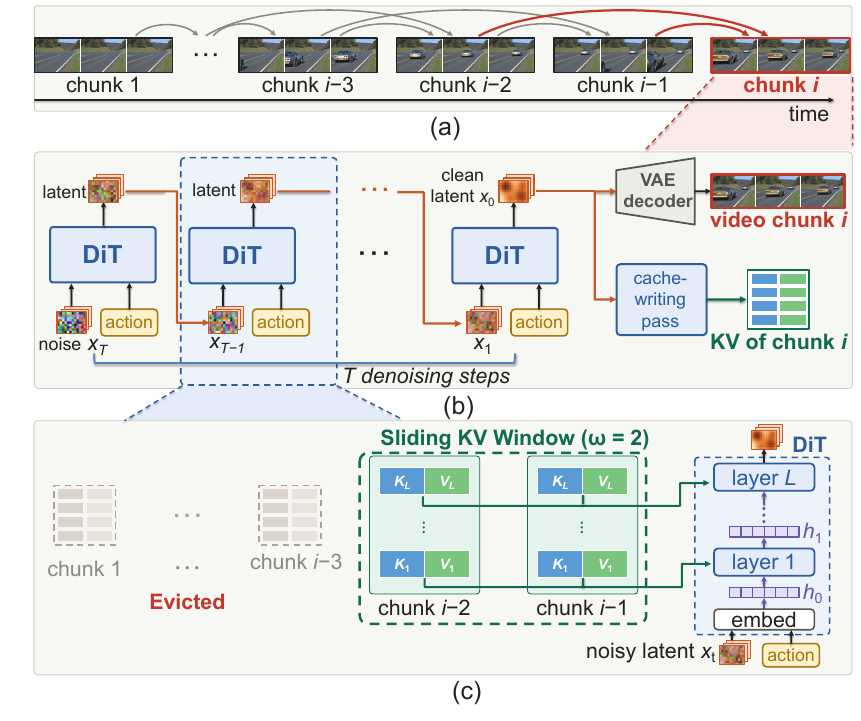}
  \vspace{-2em}
  \caption{Multi-level overview of autoregressive world models. (a) Video-level generation, one chunk at a time. (b) Chunk-level denoising and cache-writing pass. (c) Layer-level attention over a rolling KV window.}
  \label{fig:bg}
\end{figure}

\subsection{Autoregressive Video World Models}
\label{sec:bg-model}

Autoregressive video world models generate continuous video one short segment, or \emph{chunk}, at a time~\cite{yin2025causvid,huang2025selfforcing}. Figure~\ref{fig:bg} illustrates their execution across three levels.

\MyPara{Video level: autoregressive generation.}
At each step, the model takes an action and generates the next chunk conditioned on previously generated chunks (Figure~\ref{fig:bg}(a)). Because earlier chunks remain fixed once generated, the model caches their key-value (KV) tensors and reuses them in later steps rather than recomputing them.

\MyPara{Chunk level: iterative denoising.}
Each chunk is generated in a compressed latent space by a diffusion transformer (DiT)~\cite{peebles2022dit} (Figure~\ref{fig:bg}(b)). Starting from noise, the DiT runs $T$ denoising steps to produce a clean latent $x_0$, reusing the cached KV tensors and incoming action at every step. A VAE decoder converts $x_0$ into video frames, while one final DiT forward pass on $x_0$ computes the chunk's KV tensors for subsequent chunks.

\MyPara{Layer level: layer-wise attention.}
Each DiT forward pass executes $L$ transformer layers in sequence (Figure~\ref{fig:bg}(c)). At layer $\ell$, the model takes the chunk's hidden states $h_{\ell-1}$ from the previous layer, computes the chunk's KV tensors at layer $\ell$, and attends over them alongside the cached KV tensors of preceding chunks at the same layer to produce $h_\ell$. Computing a chunk at layer $\ell$ therefore depends on both layer $\ell-1$ of the current chunk and layer $\ell$ of earlier chunks.

Because video chunks pack far more tokens than text, their KV state is massive. At 480p ($832\times480$), Wan-14B encodes a three-latent-frame chunk (0.75\,s at 16~FPS) as 4,680 tokens across 40 layers, writing 3.57\,GiB of KV entries per chunk (5.1\,GB/s, or 285\,GiB per minute). To bound memory and attention costs, world models retain only a \emph{rolling KV window} of the most recent $\omega$ chunks and evict older entries as generation advances.

\subsection{Non-linear Execution in World Models}
\label{sec:bg-workload}

Unlike linear streaming, counterfactual applications repeatedly roll back to earlier states and branch along alternative trajectories. Figure~\ref{fig:app-n-trace} illustrates three representative workloads whose branching patterns stress state management in distinct ways.

\MyPara{Game exploration.}
Archive-based agents such as Go-Explore~\cite{ecoffet2021first} return to previously reached states and fan out multiple short probes to discover new regions (Figure~\ref{fig:app-n-trace}, left). This creates wide, bursty branching around hot states, demanding concurrent rollback and reuse of shared targets.

\MyPara{Robot manipulation.}
Sampling-based planners such as Jacta~\cite{jacta} incrementally expand promising intermediate nodes across varying depths of a growing search tree (Figure~\ref{fig:app-n-trace}, middle). Because any node can be revisited as value estimates update, the system must keep a large frontier of historical states restorable at low latency.

\MyPara{Driving safety testing.}
Adaptive stress testing (AST)~\cite{ast,koren2020ast} repeatedly rewinds a traffic scenario and perturbs disturbances such as pedestrian acceleration to uncover collisions (Figure~\ref{fig:app-n-trace}, right). Rollbacks have virtually no target reuse, requiring low latency without cached targets and exact restoration so failures stem from the perturbations rather than state drift.

\subsection{Characterizing Non-linear Execution}
\label{sec:bg-characterization}

\begin{table}[t]
    \centering
    \footnotesize
    \setlength{\tabcolsep}{3pt}
    \begin{tabular}{@{}lrrr@{}}
        \toprule
        & \textbf{Montezuma} & \textbf{Jacta} & \textbf{AST} \\
        \midrule
        Total video generated (h)    & 2,370   & 1.5       & 1.8        \\
        Total rollbacks              & 3,176,700 & 1,859     & 85         \\
        New chunks per rollback (mean/max)      & 3.6 / 9 & 3.9 / 9   & 99.7 / 100 \\
        Rollback target depth (mean/max)        & 973 / 2,228 & 18.7 / 25 & 185 / 445 \\
        Concurrent rollbacks         & 100     & 1         & 5          \\
        Repeated rollback targets    & 95\%    & 97\%      & 0\%        \\
        Restorable historical chunks & 57,292   & 4,910     & 7,396     \\
        \bottomrule
    \end{tabular}
    \vspace{-1em}
    \caption{Characteristics of exploration workloads.}
    \label{tab:workloads}
\end{table}

To characterize non-linear execution in practice, we collect traces from representative exploration algorithms across the three domains. We instrument their execution on conventional simulators to record state saving, restoration, and deletion operations, and map these operations to the chunk granularity of video world models. Table~\ref{tab:workloads} summarizes the resulting workloads and highlights three common execution characteristics.

\MyPara{Frequent rollback to deep historical states.}
Exploration algorithms progressively extend previously discovered trajectories through many short attempts. In Go-Explore on Montezuma's Revenge, each rollback is followed by an average of only 3.6 new chunks, while the target states lie 973 chunks into their trajectories on average. Replaying from the beginning would therefore process roughly $270\times$ as many historical chunks as newly generated ones. To prevent state restoration from dominating exploration time, the system must provide low restoration latency independent of trajectory length.

\MyPara{Large and irregularly accessed histories.}
Since the value of a historical state may only become apparent later in exploration, applications retain thousands of states for future rollback, reaching 57,292 in Montezuma. Retaining even one KV chunk per state would require 44.9\,TiB in Wan-1.3B and 200\,TiB in Wan-14B. Moreover, while 94.9\% of rollback requests in Montezuma's Revenge revisit previously requested states, 99.6\% of AST's targets are requested only once. The system must therefore support memory-efficient management of large historical state collections across diverse reuse patterns.

\MyPara{Concurrent rollbacks and forks.}
Exploration algorithms often evaluate multiple alternative trajectories in parallel. Go-Explore issues 100 rollback requests per iteration, while AST issues 5. These requests may also share restoration targets: in one Montezuma's Revenge iteration, 100 requests target only 73 distinct states. Efficient non-linear execution therefore requires coordinating restoration and generation to exploit parallelism across trajectories and reuse common restoration work while accounting for their dependencies.

Beyond these performance requirements, non-linear exploration requires exact state restoration for algorithmic correctness. Approximate restoration can alter the simulated environment and introduce errors that propagate through subsequent exploration. State restoration must therefore ensure that differences between alternative trajectories arise from application actions rather than restoration-induced errors.

\begin{figure}[t]
  \centering
  \begin{minipage}[t]{0.483\linewidth}
    \centering
    \includegraphics[width=\linewidth]{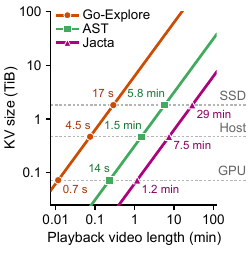}
    \vspace{-2em}
    \caption{Historical KV storage requirements across exploration workloads.}
    \label{fig:moti-storage}
  \end{minipage}\hfill
  \begin{minipage}[t]{0.483\linewidth}
    \centering
    \includegraphics[width=\linewidth]{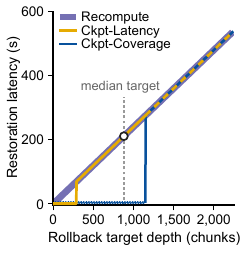}
    \vspace{-2em}
    \caption{Restoration latency versus rollback target depth.}
    \label{fig:moti-latency}
  \end{minipage}
\end{figure}

\subsection{Limitations of Existing Approaches and Design Implications}
\label{sec:bg-compare}

The workload characteristics in \S\ref{sec:bg-characterization} impose four requirements on a non-linear serving system: (1)~\emph{bounded latency} independent of target depth, (2)~\emph{scalable storage} that keeps tens of thousands of historical points restorable within a fixed budget, (3)~\emph{exact restoration} without compounding drift, and (4)~\emph{concurrent execution} that absorbs rollback bursts alongside forward generation. Existing state-management approaches fall into three paradigms, each failing at least one requirement (Table~\ref{tab:existing}).

\begin{table}[t]
  \centering
  \footnotesize
  \setlength{\tabcolsep}{0pt}
  \begin{tabular*}{\columnwidth}{@{\extracolsep{\fill}}lcccc@{}}
    \toprule
    \textbf{Approach} & \textbf{Bounded} & \textbf{Scalable} & \textbf{Exact} & \textbf{Burst} \\
                      & \textbf{latency} & \textbf{storage}  & \textbf{state} & \textbf{sched.} \\
    \midrule
    KV offloading        & $\triangle$ & \ding{55}   & \ding{51} & \ding{55} \\
    Recompute from root    & \ding{55}   & \ding{51}   & \ding{51} & \ding{55} \\
    Periodic checkpointing & $\triangle$ & $\triangle$ & \ding{51} & \ding{55} \\
    KV compaction          & $\triangle$ & $\triangle$ & \ding{55} & \ding{55} \\
    Frame re-encoding      & \ding{51}   & $\triangle$ & \ding{55} & \ding{55} \\
    \midrule
    \textbf{\tool}         & \ding{51}   & \ding{51}   & \ding{51} & \ding{51} \\
    \bottomrule
  \end{tabular*}
  \caption{Comparison of existing approaches against the requirements of non-linear execution (\S\ref{sec:bg-characterization}). \ding{51}: met; $\triangle$: met only while state fits in memory or at the expense of another requirement; \ding{55}: not met.}
  \label{tab:existing}
\end{table}

\MyPara{Full KV retention.}
Existing KV offloading systems retain historical KV tensors across GPU memory, host memory, and SSDs~\cite{jiang2026turboserve,anon2026worldmove,anon2026worldkv,anon2026slackserve}, enabling exact state restoration through direct retrieval. However, this approach faces two limitations under non-linear execution. First, storage consumption grows with the cumulative history across branches at the native KV footprint (823\,MiB per chunk on Wan-1.3B). As shown in Figure~\ref{fig:moti-storage}, even terabytes of storage are quickly exhausted, while retaining the historical states required by Go-Explore and AST alone demands 44.9 and 5.8\,TiB, respectively, far exceeding practical storage budgets. Second, even when sufficient storage is available, the large KV footprint incurs substantial data movement on the critical path of restoration. For example, restoring the 100 branches of one Go-Explore iteration may require retrieving 161\,GiB of KV windows, which takes tens of seconds even from a fast SSD.

\MyPara{Recomputation and checkpointing.}
Existing video generation systems are optimized for forward-only execution, retaining only the active KV window and evicting earlier tensors~\cite{huang2025selfforcing,streamdiffusionv2}. Supporting restoration atop these systems requires \emph{recomputation from the root}:
replaying the cache-writing pass from the beginning of the trajectory~\cite{anon2026fare}. It is exact and stores negligible state, but because each chunk attends to preceding chunks, restoration latency grows linearly with target depth. For example, restoring a state at the median depth in Go-Explore requires about 210~s of replay, only to generate four new chunks. \emph{Periodic checkpointing} stores full KV windows at a fixed interval and replays from the nearest checkpoint~\cite{king2005ttvm,ocallahan2017engineering}. However, as shown in Figure~\ref{fig:moti-latency}, no static interval resolves the tension: dense checkpoints (\emph{Ckpt-Latency}) exhaust storage quickly, whereas sparse checkpoints (\emph{Ckpt-Coverage}) incur long replay latency and still fall back to full replay once checkpoints are evicted.

\begin{figure}[t]
  \centering
  \includegraphics[width=0.85\linewidth]{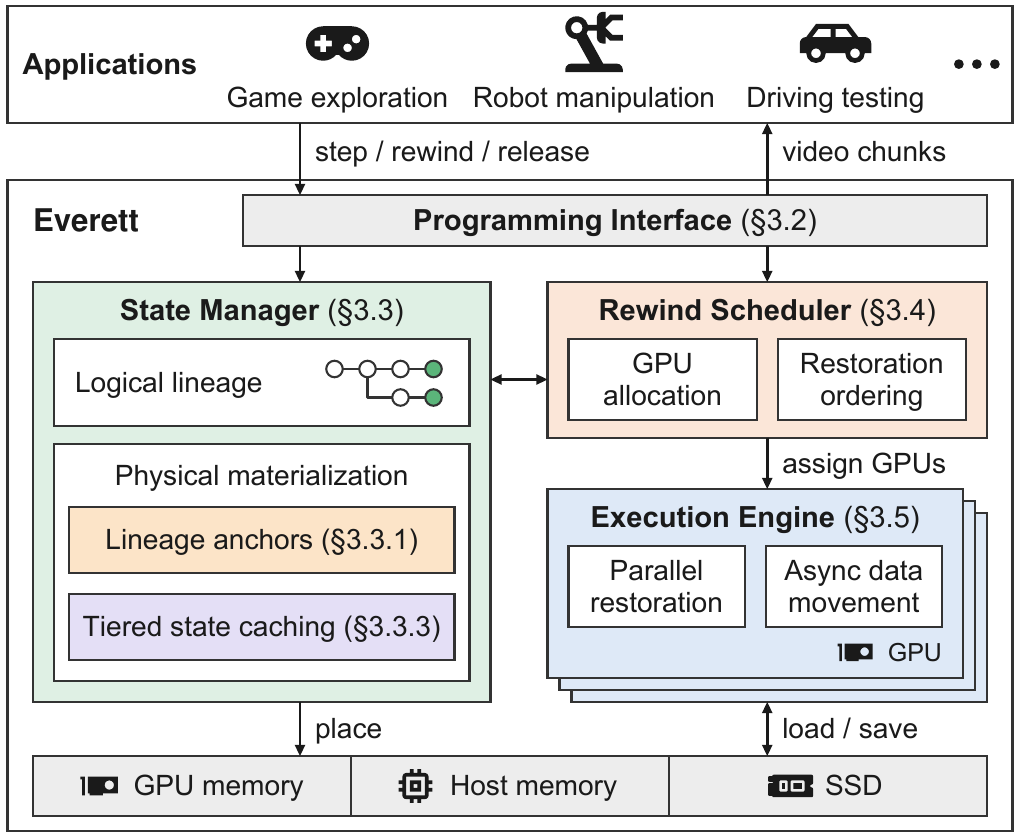}
  \vspace{-0.6em}
  \caption{Overview of \tool.}
  \label{fig:arch}
\end{figure}

\MyPara{Approximate reconstruction.}
Methods such as \emph{KV compaction} (ReelCache~\cite{reelcache}) and \emph{frame re-encoding}~\cite{yang2025longlive,sun2025worldplay} avoid storing full KV windows by reconstructing approximate windows from compressed KV entries or decoded frames. While they reduce per-chunk storage (to 44.5\,MB and 14.4\,MB on Wan-1.3B, respectively), both still exhaust tight memory budgets on long runs and, more critically, sacrifice exactness. We observe that the application's decision gets affected when the restored state of the application is non-exact. For example in Game Exploration, the agent originally leaves a corridor and reaches a staircase within four chunks. After the approximate restoration, the staircase does not appear, and the agent then concludes that this state leads nowhere and stops returning to it, although it had already found the way forward. Similarly, in Jacta, the gripper originally stays above a cube without touching it. After the approximate restoration, the same actions bring the gripper into contact with the cube. The planner then credits this contact to the actions it chose and expands the branch, although these actions do not produce the contact from the original state. In both scenes, the rollback error immediately changes the application's decision, and the wrong decision carries over to all later exploration.

\MyPara{Design implications.}
Analyzing why these approaches fail yields two core implications that guide \tool's design:
\begin{itemize}
  \item \emph{Break the opaque KV-window abstraction (\S\ref{sec:state}).} All three paradigms fail because they treat a chunk's multi-layer KV window as an indivisible unit, leaving only three choices: store it whole, replay it from a prior checkpoint, or approximate it. Meeting bounded latency, scalable storage, and exactness together requires separating a compact, non-evictable base representation that bounds exact recomputation from adaptive intermediate caches that accelerate common rollbacks across diverse reuse patterns.
  \item \emph{Co-design rollback execution with GPU scheduling (\S\ref{sec:sched}).} Even when individual restorations are bounded, treating rollbacks as isolated, first-come first-served requests breaks down under bursty exploration workloads (\eg, 100 concurrent targets in Montezuma), causing severe queueing, redundant replay of shared targets, and GPU contention with active branches. A non-linear serving runtime must therefore coordinate restoration and forward generation over a shared GPU pool.
\end{itemize}

\section{System Design}
\label{sec:design}

\begin{table}[t]
  \footnotesize
  \centering
  \label{tab:api}
  \setlength{\tabcolsep}{4pt}
  \begin{tabular}{@{}lp{0.53\linewidth}@{}}
    \toprule
    \textbf{Function} & \textbf{Behavior} \\
    \midrule
    \multicolumn{2}{@{}l}{\emph{Generation}} \\
    \begin{tabular}[t]{@{}l@{}}\texttt{\textbf{step}(branch, action)}\\\texttt{\ \ -> Point}\end{tabular}
      & Generates one chunk on a branch and returns the new point.
\\
    \begin{tabular}[t]{@{}l@{}}\texttt{\textbf{rewind}(points)}\\\texttt{\ \ -> list[Branch]}\end{tabular}
      & Returns to each given point and creates a new branch there.
\\
    \midrule
    \multicolumn{2}{@{}l}{\emph{Liveness}} \\
    \texttt{\textbf{release}(point | branch)}
      & Declares that the program will not return to a point or a branch.
\\
    \bottomrule
  \end{tabular}
  \caption{Overview of the \tool API.}
  \label{tab:api}
\end{table}

\subsection{Overview}

Figure~\ref{fig:arch} illustrates the architecture of \tool. \tool supports efficient non-linear execution by decoupling the logical lineage of simulation trajectories from the physical materialization of their execution states.
At the frontend, \tool exposes a minimal programming interface for advancing, rewinding, and releasing simulation states, while abstracting away the underlying state management and execution (\S\ref{sec:frontend}).
The \emph{State Manager} maintains the logical lineage of simulation trajectories in a version tree. It preserves historical states in the form of compact Lineage Anchors and adaptively materializes richer state representations at different granularities across GPU memory, host memory, and SSD, balancing storage consumption against restoration costs (\S\ref{sec:state}).
To accommodate the distinct execution characteristics and fluctuating resource demands of state restoration and forward generation, the \emph{Rewind Scheduler} estimates restoration costs based on available state representations, determines request execution order, and dynamically allocates resources from a shared GPU pool (\S\ref{sec:sched}).
The \emph{Execution Engine} realizes these scheduling decisions through dependency-aware parallel restoration and asynchronous data movement, allowing restoration to scale across GPUs while minimizing communication and I/O overheads (\S\ref{sec:accel}). 
Together, these components enable exact, low-latency state restoration from arbitrary historical points under a fixed storage budget.

\subsection{Programming Interface}
\label{sec:frontend}

Existing video serving systems offer no general way for a program to express rewind.
\tool therefore provides an interface of three operations, \texttt{step}, \texttt{rewind}, and \texttt{release} (Table~\ref{tab:api}).
The program never refers to how or where a point is stored; \S\ref{sec:state}--\S\ref{sec:accel} describe how the underlying \tool system manages this state.

\begin{figure}[t]
\centering
\begin{minipage}[c]{0.55\linewidth}
{\footnotesize
\begin{verbatim}
1 p1 = step(b, "right")
2 p2 = step(b, "right")
3 p3 = step(b, "right")
4 [c] = rewind([p1])
5 q1 = step(c, "left")
\end{verbatim}
}
\end{minipage}\hfill
\begin{minipage}[c]{0.43\linewidth}
\centering
\includegraphics[width=\linewidth]{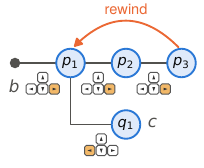}
\end{minipage}
\caption{A program on the \tool API (left) and the version tree that it builds (right). Each edge is one chunk, labeled with the arrow key pressed in it.}
\label{lst:novelty}
\end{figure}

We illustrate the API with the program in Figure~\ref{lst:novelty}, which plays Montezuma's Revenge~\cite{ecoffet2021first}.
The program generates three chunks on branch \texttt{b}, each with the action \texttt{right} (lines~1--3), which creates the points \texttt{p1}, \texttt{p2}, and \texttt{p3}.
It then rewinds to \texttt{p1}, which creates a new branch \texttt{c} there (line~4), and generates one chunk on \texttt{c} with the action \texttt{left} (line~5).
Novelty search on this game (\S\ref{sec:bg-workload}) repeats these steps in a loop: each iteration rewinds to 100 archived points at once, generates up to 9 chunks on each new branch, archives the points that reach new game states, and releases the other points and the branch.

\subsection{State Representation and Management}
\label{sec:state}
\label{sec:backend}

\subsubsection{Lineage Anchor as the Unit of Storage}
\label{sec:lineage-anchor}

\begin{figure}[!t]
  \centering
  \includegraphics[width=0.8\linewidth]{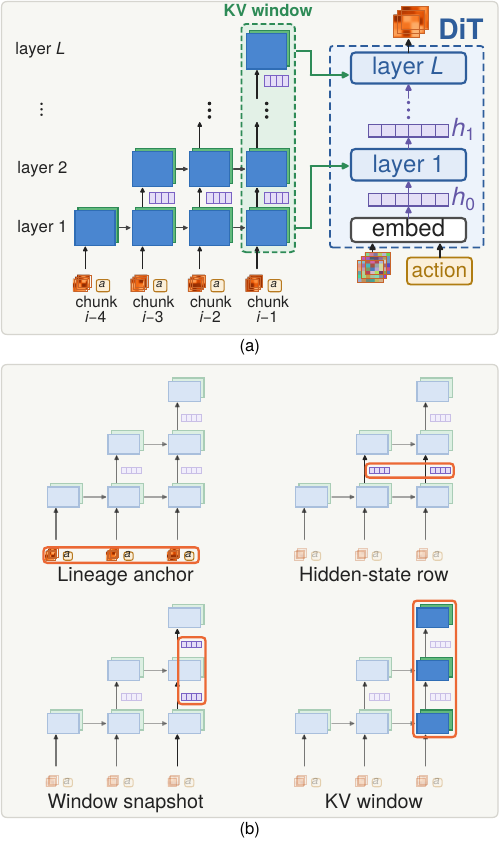}
  \vspace{-1em}
 \caption{The dependency triangle (a) and the stored forms (b).}
  \label{fig:lineage-anchor}
\end{figure}

\tool observes KV dependencies at the granularity of a layer (Figure~\ref{fig:lineage-anchor}a).
Layer~$\ell$ of a chunk attends only to layer~$\ell$ of the chunks in its KV window (Figure~\ref{fig:bg}c), and the KV of a chunk at layer~$\ell$ is computed only from the latent that layer~$\ell{-}1$ of the same chunk passes up.
Every layer further down therefore adds only $\omega$ earlier chunks, and the dependency ends at layer~1.
The cells that a KV window needs thus form a triangle whose base spans $\omega L$ chunks, a size set by $\omega$ and $L$ rather than by how deep the target lies in the history, and KV outside the triangle is never needed.

The base of the triangle is the input of the pass that writes the KV of each chunk, namely the clean latent $x_0$ and the action of the chunk (Figure~\ref{fig:bg}b).
\tool stores this input for every generated chunk and calls it the chunk's \emph{lineage anchor}.
On Wan~1.3B at $480{\times}832$, a lineage anchor takes 0.57~MiB per chunk, whereas the KV of the chunk takes 823~MiB, $1{,}440\times$ more.
Because a restoration reruns the same computation on the same lineage anchors, the restored window is bitwise identical to the original one (\S\ref{sec:eval-exact}).
\tool never evicts lineage anchors, so they are the last resort from which any live point can be restored; within the default budget of \S\ref{sec:eval-setup}, they keep about 681 hours of video, or about 3.3 million points, restorable (\S\ref{sec:eval-analysis}).

Restoring from lineage anchors alone, however, recomputes the whole triangle, which takes 6.6~s for one rewind on one GPU (\S\ref{sec:eval-overhead}), and applications rewind often.
\tool therefore keeps richer forms of state on top of lineage anchors.
Because each of them can be recomputed from lineage anchors, it acts as a cache: keeping it shortens restorations, and dropping it never makes a point unrestorable.
The rest of this section introduces these forms (\S\ref{sec:state-forms}), describes how \tool places them as the history outgrows memory (\S\ref{sec:state-placement}), and illustrates both with an example (\S\ref{sec:version-tree}).

\subsubsection{State Representation}
\label{sec:state-forms}

Figure~\ref{fig:lineage-anchor}b shows which cells of the triangle each of the four stored forms keeps; each form fills a gap that the others leave.
The sizes and restoration times below are for Wan~1.3B at $480{\times}832$ on one GPU (\S\ref{sec:eval-overhead}).
The \emph{lineage anchor}, 0.57~MiB per chunk, is the only form small enough to keep for every chunk, so every live point remains restorable.
The \emph{hidden-state row} bounds the cost of restoring any point.
Many targets are requested only once, as in AST, so \tool cannot prepare state for each point in advance.
A row stores one layer every $r$ layers for each chunk, 13.7~MiB per chunk and row, and the triangles of all points that pass through the chunk share it, so \tool can keep rows for every chunk.
A restoration then recomputes only the small triangles between two rows, at a cost set by $r$ rather than by the depth of the target, about 1.0~s, and these small triangles are independent, so a restoration spreads across GPUs (\S\ref{sec:accel}).
The interval $r$ trades space for speed: a wider $r$ saves space, and a narrower $r$ restores faster.
The \emph{window snapshot} speeds up the points that applications return to.
With rows, every restoration still takes about 1~s, whereas rewinds concentrate on points requested before, such as 95\% of the rewinds in Montezuma.
A window snapshot belongs to a single point and takes 836~MiB, too much to keep for every point, but a restoration has already computed its contents, so retaining them costs no extra computation, and the next rewind to that point takes only 0.13~s.
It thus serves as a cache for frequently requested points.
The \emph{KV window} serves the branches that are generating, which read the KV directly; it takes 1.61~GiB per point and restores in 0.013~s without any recomputation.
Together, the four forms range from small and slow to large and fast, from 0.57~MiB to 1.61~GiB and from 6.6 to 0.013~s.
Only the lineage anchor must be kept, and every other form is a cache over it that \tool can drop; the scheduler prices every restoration by the form that its target holds (\S\ref{sec:sched}).

\subsubsection{State Management}
\label{sec:state-placement}

The forms of \S\ref{sec:state-forms} determine what \tool can store for a point, but not what it should store as the session runs.
Because the history only grows while the budgets of GPU memory, host memory, and SSD stay fixed, \tool must continually decide which form each point holds and in which tier.

These decisions rest on one observation and two requirements.
The observation is that every form can be replayed from lineage anchors, so a point remains restorable whichever form it is promoted or demoted to.
The first requirement comes from the applications, whose rewind targets are deep, numerous, and unpredictable (\S\ref{sec:bg-characterization}), so no point may take significantly longer to restore than the others.
The second requirement comes from the system, whose GPU memory, host memory, and SSD offer increasing capacity at decreasing speed while GPU memory also serves the generation in progress; the tier of each form must therefore suit its size, and moving a form between tiers must not slow down generation or restoration.

\tool translates them into two design rules.
First, it treats lineage anchors as the floor and every other form as a cache: lineage anchors are never evicted, and the remaining space trades how much each point is accelerated against how many points are accelerated, with priority on coverage.
Second, it assigns each tier the role that suits it: GPU memory holds the KV that generation and restoration produce, host memory holds hidden states and window snapshots, and the SSD extends host memory as the history outgrows it, while all movement between tiers happens in the background, off the critical path.

Under these rules, a point changes form and tier over its lifetime without any extra computation.
Generating a chunk stores its lineage anchor and its hidden states at every $r$-th layer, both of which the forward pass already produces, while its KV stays in GPU memory.
Restoring a point retains the inputs of its window at every layer as its window snapshot, while the restored KV stays in GPU memory.
When space runs short, GPU memory drops its oldest KV and host memory demotes window snapshots and then hidden states to the SSD, widening $r$ if space remains short; once releases free space, $r$ narrows again.
GPU memory thus serves the generation in progress, while host memory and SSD keep every point restorable within a bounded time.

\subsubsection{Tracking Points in a Version Tree}
\label{sec:version-tree}

\begin{figure}[t]
  \centering
  \includegraphics[width=\linewidth]{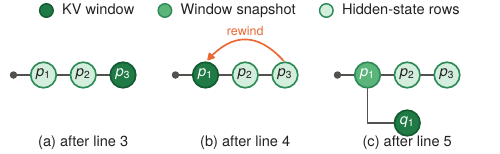}
  \vspace{-2em}
  \caption{Version tree of the program in Figure~\ref{lst:novelty}.}
  \label{fig:version-tree}
\end{figure}

We illustrate these rules with the example program of \S\ref{sec:frontend}.
Figure~\ref{fig:version-tree} shows its version tree at three moments, coloring each point by the richest form it currently holds.

After line 3 (Figure~\ref{fig:version-tree}a), branch \texttt{b} has generated \texttt{p1}, \texttt{p2}, and \texttt{p3}.
The latest point \texttt{p3} still holds its KV window, whereas the KV of the earlier points \texttt{p1} and \texttt{p2} has been dropped, leaving their hidden states.

After line 4 (Figure~\ref{fig:version-tree}b), the rewind restores \texttt{p1} from its hidden states, so \texttt{p1} holds a KV window again, and the restoration also keeps a window snapshot of \texttt{p1}.
To make room, the KV of \texttt{p3} is dropped, and \texttt{p3} falls back to its hidden states.

After line 5 (Figure~\ref{fig:version-tree}c), branch \texttt{c} has generated \texttt{q1}, which holds a KV window.
The KV of \texttt{p1} has been dropped, but the window snapshot kept by its restoration remains, so a later rewind to \texttt{p1} finishes sooner.

A point thus rises to a richer form when it is accessed and falls back over time, while its lineage anchor always remains and no transition requires extra computation.

\subsection{Rewind Scheduling}
\label{sec:sched}

Rewind requests and generation requests coexist and share one pool of GPUs.
Applications explore in a closed loop: each action depends on the frame just generated, and the targets of the next rewinds depend on the outcomes of the current branches (\S\ref{sec:bg-characterization}).
Every rewound branch therefore advances as a serial chain that cannot generate until its restoration completes, so each second its first frame is delayed delays the whole chain by the same second, while branches that are already generating must keep pace with real time.
Dividing the GPUs between the two kinds of requests thus becomes a scheduling problem of its own.

\subsubsection{The Problem}
\label{sec:sched-problem}

\MyPara{Rewind and generation requests depend on each other.}
A branch can generate only after its rewind is restored, and the chunks that it generates in turn become points that later rewinds may target.
The work therefore forms a graph that unfolds over time and whose shape depends on how earlier requests were scheduled.

\MyPara{The load shifts at every rewind.}
Each rewind abruptly turns the demand for GPUs from generation to restoration, and the demand turns back to generation once the restorations finish.

\algdef{SE}[ON]{On}{EndOn}[1]{\textbf{on} #1\textbf{:}}{}
\algtext*{EndOn}\algtext*{EndFor}\algtext*{EndIf}\algtext*{EndWhile}\algtext*{EndFunction}

\begin{algorithm}[t]
\small
\caption{Dividing the GPUs between generation and restoration.}
\label{alg:pool}
\begin{algorithmic}[1]
\Require Number of GPUs $N$, real-time floor width $w_{\mathrm{rt}}$, set $S$ of branches waiting for their next chunk, remaining restoration work $W$, per-chunk generation time $c$, current number of generation groups $k_{\mathrm{cur}}$, and threshold $\tau$.
\Ensure Number of generation groups $k^\ast$; the remaining GPUs go to restoration.
\State \textbf{if} $S = \emptyset$ \textbf{then return} $0$ \hfill \textcolor{blue}{/* all GPUs restore */}
\For{$k = 1$ to $\lfloor N / w_{\mathrm{rt}} \rfloor$}
  \State $T_k \gets \max\left( |S| \cdot c / k,\ W / (N - k \cdot w_{\mathrm{rt}}) \right)$ \hfill 
\EndFor
\State $k^\ast \gets \arg\min_k T_k$
\State \textbf{if} $T_{k_{\mathrm{cur}}} - T_{k^\ast} < \tau$ \textbf{then} $k^\ast \gets k_{\mathrm{cur}}$ \hfill \textcolor{blue}{/* avoid oscillation */}
\State Give each group $w_{\mathrm{rt}}$ GPUs, preferring those that hold the windows of branches in $S$
\State \Return $k^\ast$
\end{algorithmic}
\end{algorithm}

\MyPara{Using more GPUs trades latency for throughput.}
Both kinds of requests can run on varying numbers of GPUs: more GPUs shorten a single request but lower the efficiency of each GPU.
Moreover, a branch continues most cheaply on the GPUs that already hold its window.

This is the classic problem of scheduling malleable tasks~\cite{turek1992approximate,mounie1999efficient}, which is NP-hard even offline.
Rewind scheduling adds precedence between requests, online arrivals, a real-time floor on generation, and data locality, so an exact solution is out of reach.

Exactness turns the number of GPUs into a pure performance knob: restoration and generation produce the same bits on any number of GPUs.
Generation only needs to hold a real-time floor, and every GPU above that floor is as elastic as restoration.
\tool therefore first secures the real-time floor for every generating branch and then distributes the remaining GPUs elastically among restorations according to the queue.

\subsubsection{Scheduling Around a Shared Pool}
\label{sec:sched-design}

\tool schedules around one shared pool of GPUs at two levels.

\begin{algorithm}[t]
\small
\caption{Ordering and sizing restorations.}
\label{alg:restore}
\begin{algorithmic}[1]
\Require Restoration requests $R$ of a batch, each with a target point; widths $\mathcal{W} = \{1, 2, 4, 8\}$; cost model $\ell(r, w)$, the time to restore the target of $r$ from its current storage form on $w$ GPUs.
\Ensure The start order and the width of every restoration.
\State Merge requests with the same target into one; the others copy its restored window \hfill \textcolor{blue}{/* deduplicate */}
\State Sort $R$ in ascending order of $\ell(r, 1)$ into queue $Q$ \hfill \textcolor{blue}{/* shortest first */}
\While{a GPU is free \textbf{and} $Q \neq \emptyset$}
  \State $r \gets$ head of $Q$
  \State \textbf{if} $r$ is the first restoration of the batch \textbf{then} $w \gets \arg\min_{w \in \mathcal{W}} \ell(r, w)$ \hfill 
  \State \textbf{else} $w \gets$ the width that minimizes the predicted total waiting time of $Q$
  \State \textbf{if} no aligned block of $w$ GPUs is free \textbf{then break} \hfill \textcolor{blue}{/* wait for the next free GPU */}
  \State Start $r$ on these $w$ GPUs and remove $r$ from $Q$
\EndWhile
\end{algorithmic}
\end{algorithm}

\MyPara{Dividing the pool.}
Whenever a restoration completes or a chunk finishes, the upper level (Algorithm~\ref{alg:pool}) decides how many generation groups to run, each at least as wide as the real-time floor, and gives the remaining GPUs to restoration.
It chooses the number of groups that minimizes the larger of two times: the time to generate the next chunk of every waiting branch, and the time to finish the remaining restorations.
Among the waiting branches, those that have just been restored and wait for their first frame go first, and each generation group preferably runs on the GPUs that hold the window of its branch.

\MyPara{Orchestrating restorations.}
The lower level (Algorithm~\ref{alg:restore}) restores each point only once and lets the other branches on that point copy its window.
It predicts the latency of every restoration on different numbers of GPUs with a cost model and runs the shortest first.
It gives the first restoration of a batch the number of GPUs that finishes it soonest, so that generation starts early, and gives every other restoration the number that minimizes the total waiting time.

The upper level thus balances the GPUs between the two kinds of requests, and the lower level follows the classic two-phase approach of first fixing the number of GPUs and then running the shortest first.
Because every generation group holds the real-time floor, generation after the first frame proceeds at least in real time in every system, so the systems differ mainly in their first frame, which is why the evaluation measures TTFF.

\subsection{Additional Optimizations}
\label{sec:accel}

\S\ref{sec:state} decides which form each point holds and in which tier, and \S\ref{sec:sched} decides when restoration and generation run and on which GPUs.
Running these decisions on GPUs, however, exposes several overheads of their own.
Building on the two designs, \tool adds three design ideas that remove these overheads.

\noindent\textbf{Keeping state movement off the critical path.}
The state management of \S\ref{sec:state} places state across GPU memory, host memory, and SSD, so state keeps moving in both directions: generation writes lineage anchors and hidden states out of the GPU, and restoration reads them back from host memory and SSD.
If computation waited for this movement, both generation and restoration would slow down.
\tool therefore designs its data path around write-behind and read-ahead.
Generation defers its writes, restoration issues its reads ahead of the computation that needs them, and data moves directly between storage and the GPU that uses it instead of through a central node.
As a result, keeping every point restorable adds little to the cost of generation, and the latency of a restoration approaches its computation time.

\noindent\textbf{Splitting restorations along their dependencies.}
The scheduler of \S\ref{sec:sched} trades GPUs for latency, which pays off only if a restoration finishes sooner on more GPUs.
Hidden states make this possible: they cut the triangle into independent small triangles, which can be assigned one per GPU.
A restoration with no hidden states to start from, however, has dependencies between consecutive layers and cannot be split this way.
\tool therefore splits a restoration wherever its parts are independent, which requires no communication, and pays for communication only where a dependency remains.
Whatever form it starts from, a restoration thus finishes sooner on more GPUs, which lets the scheduler trade GPUs for latency.

\noindent\textbf{Keeping completion work off critical resources.}
The shared pool of \S\ref{sec:sched} keeps every GPU busy only if it is redivided as soon as the load changes.
A finished restoration, however, still leaves completion work behind: retaining window snapshots and hot KV, delivering the branch, and installing its window.
If this work held the GPUs and the main loop of the scheduler, the next restoration or generation would wait, and the redivision of the pool would take effect late.
\tool therefore returns the GPUs of a restoration to the pool as soon as its computation finishes, and performs the completion work off to the side or later.
As a result, GPUs stay busy between consecutive restorations, and the redivision of the pool takes effect promptly.

\section{Implementation}
\label{sec:impl}

\tool is a standalone runtime of about 23K lines of Python on PyTorch.
It supports three model families, Wan~\cite{wan2025}, LongLive~\cite{yang2025longlive}, and Cosmos~\cite{cosmos3}, and its own execution engine performs generation, restoration, and parallel execution across GPUs, including sequence parallelism.
Every GPU holds a full copy of the model, and GPU~0 additionally runs the API, the version tree, and the scheduler, while the other GPUs execute the computation that GPU~0 sends them.
Stored state does not depend on how a model is parallelized, so supporting a new model requires only an adapter.

\tool implements the data path of \S\ref{sec:accel} as follows.
The host tier is a shared-memory file that every GPU maps, so each GPU reads and writes its own state directly.
When a restoration starts, \tool already knows which stored states each GPU will read and in what order, so it issues these reads ahead of time in that order.
When a restoration is split across GPUs, the hidden states at the boundaries move directly between GPUs over NCCL, while control messages travel on a separate channel and do not compete with them for bandwidth.
GPUs change hands only where no computation is interrupted: generation gives up its GPUs between chunks.

Parts of the implementation and its tests were written with the assistance of Claude Code, a coding agent.
The authors designed the system, its mechanisms and policies, and the evaluation, and reviewed all generated code.

\section{Evaluation}
\label{sec:eval}

\setcounter{topnumber}{3}
\setcounter{dbltopnumber}{2}
\renewcommand{\topfraction}{0.9}
\renewcommand{\dbltopfraction}{0.9}
\renewcommand{\textfraction}{0.07}
\renewcommand{\floatpagefraction}{0.85}
\renewcommand{\dblfloatpagefraction}{0.85}

\begin{figure*}[!t]
  \centering
  \includegraphics[width=\textwidth]{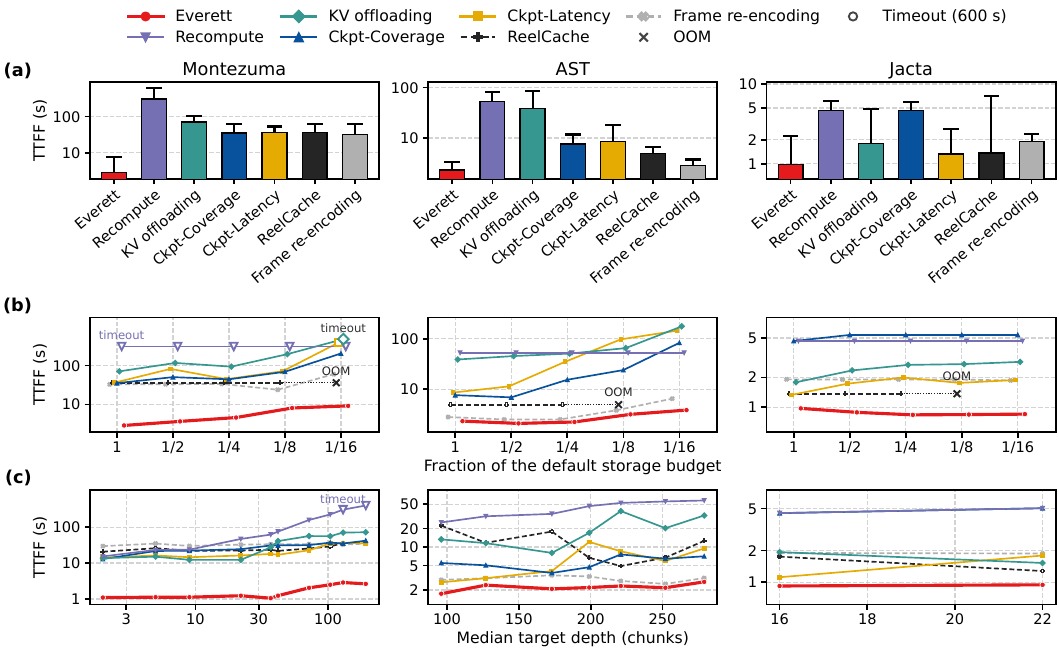}
  \caption{End-to-end TTFF comparison on the three applications under (a) the default storage budget, (b) shrinking storage budgets, and (c) increasing rewind depths.}
  \label{fig:eval-e2e}
\end{figure*}

\subsection{Setup}
\label{sec:eval-setup}

\noindent\textbf{Hardware.}
All experiments run on one node with eight NVIDIA A100 GPUs of 80~GB each.
Every system receives the same budget for stored state: 320~GiB of GPU memory, 40~GiB on each GPU with the rest left to model weights and activations, 480~GiB of host memory, and 1~TiB of SSD.
We call this the $\times1$ budget.
Every GPU holds a full copy of the model weights.
\tool runs generation on groups at least as wide as the real-time floor and restores on any number of GPUs (\S\ref{sec:sched}).

\noindent\textbf{Models.}
The main model is the causal streaming version of Wan~1.3B~\cite{streamdiffusionv2}, which generates $480{\times}832$ video with 30 layers and four denoising steps per chunk and attends over a KV window of a fixed number of chunks.
To test other model families, we also run LongLive~1.3B~\cite{yang2025longlive} and Cosmos3-Nano~\cite{cosmos3}.

\noindent\textbf{Metric.}
We report the time to first frame (TTFF) of each \texttt{rewind} as the sum of three parts: the time from its submission until its window is restored, the time to install the window for generation, and the time to generate the first chunk of its branch.
Applications explore in a closed loop, so a rewound branch advances as a serial chain, and every second its first frame is delayed delays the whole chain by the same second.
Because every generation group holds the real-time floor, the systems differ mainly in this first frame (\S\ref{sec:sched}).
Every rewind runs with a timeout of 600~s.

\noindent\textbf{Applications.}
We run three published algorithms, one from each workload class of \S\ref{sec:bg-workload}: Go-Explore on Montezuma's Revenge~\cite{goexplore} for game exploration, adaptive stress testing (AST)~\cite{ast} for self-driving safety testing, and Jacta~\cite{jacta} for robot manipulation.
For each algorithm, we record the states that its released code saves, returns to, and discards, and we replay a contiguous window of this record through the \tool API.
Each application stresses a different aspect of the system.
Montezuma submits 100 rewinds at once in every round, 95\% of which return to a state restored before, so it stresses concurrent rewinds and the reuse of state.
Given the prohibitive cost of replaying its full trace (2,370~hours of generated video), we sample replay windows from a 290.9-hour segment of the trace.
AST requests almost every target only once, so it stresses restorations that cannot reuse earlier ones.
Jacta issues a single rewind per round to a shallow target, so it is the lightest load.

\noindent\textbf{Baselines.}
We compare \tool with the six baselines of \S\ref{sec:bg-compare}.
KV offloading~\cite{anon2026worldkv} keeps the KV entries of every chunk and offloads them to host memory and SSD when GPU memory runs out.
Recompute replays generation from the root of the session.
Ckpt-Latency and Ckpt-Coverage keep a KV window every 8 and every 32 chunks, respectively, and replay from the nearest one.
For ReelCache~\cite{reelcache}, we run its released system and do not count the time it spends preparing its cache before a rewind.
Frame re-encoding re-encodes the decoded frames of the history into a KV window.
We call the first four the exact baselines and the last two the approximate baselines, because only the first four restore the original state.
Every baseline runs generation on a fixed group of GPUs and serves restorations first-come first-served on all eight GPUs, without any mechanism of \tool.

\subsection{End-to-End Performance}
\label{sec:eval-e2e}

\noindent\textbf{TTFF vs. application.}
\tool achieves the lowest mean TTFF on all three applications (Figure~\ref{fig:eval-e2e}a), $11\times$, $1.2\times$, and $1.4\times$ below the fastest baseline on Montezuma, AST, and Jacta.
The gap is largest on Montezuma, where 100 rewinds arrive at once.
Every restoration of a baseline either replays many chunks or reads a whole KV window, so these rewinds form a long queue.
\tool keeps every restoration short with its intermediate forms, and its scheduler keeps short restorations from waiting behind long ones.
On AST and Jacta, which submit few rewinds per round, the approximate baselines come close to \tool, but they do not restore the original state (\S\ref{sec:eval-exact}).

\noindent\textbf{TTFF vs. storage budget.}
As the budget shrinks, \tool slows down gracefully and keeps every point restorable, whereas the baselines slow down sharply, time out, or run out of memory (Figure~\ref{fig:eval-e2e}b).
When the budget shrinks by $16\times$, the mean TTFF of \tool on Montezuma rises by only $3.2\times$.
At this budget, the fastest baseline on Montezuma is $6.5\times$ slower than \tool, the fastest exact baseline on AST is $14\times$ slower, and ReelCache runs out of memory on all three applications.
Each baseline stores a single form of state, so a smaller budget either moves this form to a slower tier or drops it.
\tool instead moves hidden states and window snapshots to SSD and then widens the interval $r$, while it keeps every lineage anchor.

\noindent\textbf{TTFF vs. rewind depth.}
We replay ten windows of Montezuma, eight of AST, and nine of Jacta, taken at increasing points of each record, so that the median depth of their targets ranges from 2 to 279 chunks.
The mean TTFF of \tool stays flat as the depth grows (Figure~\ref{fig:eval-e2e}c): it stays at or below 2.9~s on Montezuma and 2.7~s on AST at every depth, while that of Recompute rises by $26\times$ over the same depths.
The lineage anchor and the dependency triangle bound a restoration to the cells of the triangle, so it never replays the whole history.

\begin{figure}[!t]
  \centering
  \includegraphics[width=\columnwidth]{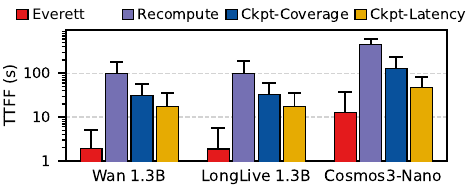}
  \caption{TTFF comparison on different model families.}
  \label{fig:eval-models}
\end{figure}

\noindent\textbf{TTFF vs. model.}
The gains of \tool come from the structure of a bounded KV window rather than from Wan~1.3B (Figure~\ref{fig:eval-models}).
\tool reduces the mean TTFF by $8.8\times$, $9.3\times$, and $3.7\times$ compared to Ckpt-Latency on Wan~1.3B, LongLive, and Cosmos3-Nano, and the order of the systems is the same on all three models.
The mechanisms of \tool rely only on chunk-by-chunk generation and a bounded KV window (\S\ref{sec:lineage-anchor}).
LongLive changes what the window holds, adding attention-sink frames from the start of the video, and Cosmos3-Nano changes the backbone itself, and neither changes these two properties.
ReelCache and Frame re-encoding do not support these models and are therefore omitted.

\subsection{Restoration Exactness}
\label{sec:eval-exact}

\begin{figure}[!t]
  \centering
  \includegraphics[width=\columnwidth]{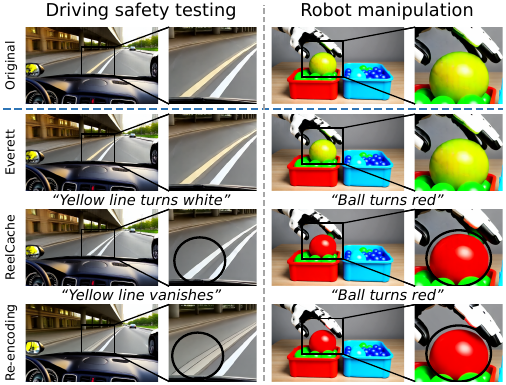}
  \caption{The first chunk generated after a restoration on AST (driving) and Jacta (robot), compared with the original.}
  \label{fig:eval-exact}
\end{figure}

\begin{figure}[!t]
  \centering
  \includegraphics[width=\columnwidth]{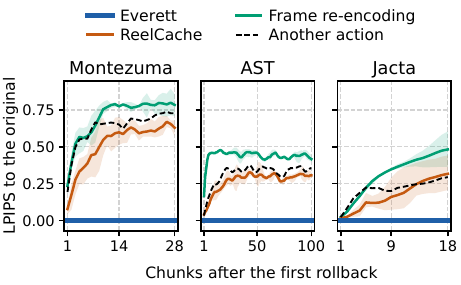}
  \caption{LPIPS~\cite{zhang2018lpips} distance to the original along the rewinds recorded in the trace of each application}
  \label{fig:eval-drift}
\end{figure}

After a restoration, we regenerate the chunks that followed the restored state and compare them with the original chunks, so any difference comes from the error of the restoration method.
Figure~\ref{fig:eval-exact} shows the first chunk generated after a restoration.
The frames of \tool are bit-identical to the original.
Both approximate baselines alter the scene that the application observes: on AST, the yellow lane line changes color or vanishes, and on Jacta, the ball to be sorted was changed to red.
Without the yellow line that separates opposing traffic, the driving policy under test may enter the oncoming lane, and AST then attributes the resulting collision to the disturbance that it applied; with a red ball, a planner that sorts by color places the ball in a different box. Both examples show that the error introduced by the approximate baselines could contribute to misjudgement. 

Figure~\ref{fig:eval-drift} measures how large the error of a restoration becomes as generation continues.
We follow the rewinds recorded in the trace of each of the three applications and report the learned perceptual image patch similarity (LPIPS)~\cite{zhang2018lpips} distance of every regenerated chunk to the original.
The dashed line is a reference: within the same application and from the same rewind target, we generate a video with a different action and report its LPIPS distance to the original.
This distance represents how far apart two different branches are.
At the last chunk, the error of the approximate baselines is 87--164\% of the dashed line.
The error of an approximate restoration is therefore already as large as the change caused by a different action, or even larger.
\tool stays at zero throughout, and all 466 chunks of the three applications are bit-identical to the original.
A restoration of \tool repeats the original computation (\S\ref{sec:lineage-anchor}), whereas the approximate baselines restore a KV window that differs from the original one, and every later chunk attends to it.

\subsection{Storage Efficiency}
\label{sec:eval-analysis}

\begin{figure}[!t]
  \centering
  \includegraphics[width=\columnwidth]{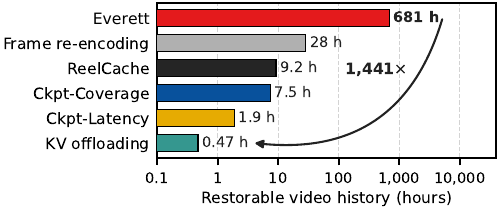}
  \caption{Restorable video history under the default storage budget.}
  \label{fig:eval-cover}
\end{figure}

With the same budget, \tool keeps a far longer history restorable than every baseline in Figure~\ref{fig:eval-cover}.
We include only baselines with a practical restoration time and omit Recompute, whose restoration time grows with the depth of the target and becomes too long (Figure~\ref{fig:eval-e2e}c).
\tool keeps 681~hours of video restorable, $24\times$ longer than the longest baseline, Frame re-encoding, and $1{,}441\times$ longer than the shortest, KV offloading.
\tool must keep only the lineage anchor of each chunk, 0.6~MB, because every richer form is a cache that it can drop.
In contrast, these baselines must keep the frames, compressed KV entries, or full KV entries of each chunk, which are one to three orders of magnitude larger.

\subsection{Ablation Study}
\label{sec:eval-ablation}

\begin{figure}[!t]
  \centering
  \begin{minipage}[b]{0.49\columnwidth}
    \centering
    \includegraphics[width=\linewidth]{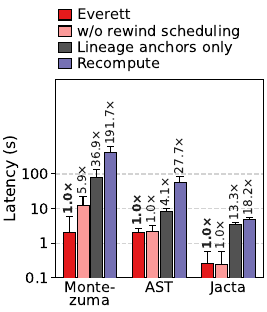}\\[-0.2em]
    {\small (a)}
  \end{minipage}\hfill
  \begin{minipage}[b]{0.49\columnwidth}
    \centering
    \includegraphics[width=\linewidth]{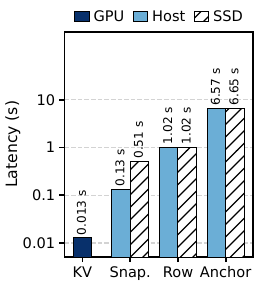}\\[-0.2em]
    {\small (b)}
  \end{minipage}
  \caption{Restoration latency when removing parts of \tool (a) and when restoring from each stored form in each memory tier (b).}
  \label{fig:eval-ablation}
\end{figure}

We measure the restoration latency, the time from the submission of a rewind until the restored window is in place on the generating GPUs (Figure~\ref{fig:eval-ablation}a).
Both the intermediate forms and the scheduler contribute, the gain of the scheduler comes from concurrent rewinds, and lineage anchors alone still outperform Recompute, which also keeps only the inputs.
Removing the scheduler slows down restoration by $5.9\times$ on Montezuma, removing the intermediate forms as well slows it down by $4.1$--$37\times$ on the three applications, and lineage anchors alone remain $5.2\times$ faster than Recompute on Montezuma.
The scheduler matters mainly on Montezuma, where 100 concurrent rewinds wait in a queue, whereas AST and Jacta submit only five and one rewinds per round and leave no queue to shorten.
The intermediate forms shorten every restoration on all three applications.

\subsection{Overhead Analysis}
\label{sec:eval-overhead}

Next, we investigate how the stored form and the storage tier of a target affect the latency of a single restoration (Figure~\ref{fig:eval-ablation}b).
We restore 20 targets of AST one at a time on a single GPU, from each form in host memory and on SSD.
The restoration time grows as the form keeps less state: it takes 0.013~s from a KV window in GPU memory, 0.13~s from a window snapshot, 1.0~s from hidden states, and 6.6~s from a lineage anchor.
Placing a form on SSD instead of host memory adds 0.37~s to a restoration from a window snapshot, but at most 0.08~s to a restoration from hidden states or a lineage anchor.
\tool overlaps the reads from SSD with recomputation, so the more a restoration recomputes, the more of its reads it hides.
A window snapshot leaves little to recompute and cannot hide its reads, which is why \tool keeps window snapshots in host memory and evicts them first (\S\ref{sec:state-placement}).
Because this setup restores one target at a time on a single GPU, its latencies are longer than the TTFF of the end-to-end experiments, which split restorations across GPUs.

\section{Related Work}
\label{sec:related}

\noindent\textbf{Serving streaming video generation.}
Diffusion serving systems schedule one-shot requests that keep no state between them~\cite{xia2025tridentserve,ahmad2024diffserve,yin2026vllm,anon2026latentparallel}.
Streaming systems instead keep a KV window per session: they accelerate one stream with pipelined denoising and optimized inference engines~\cite{kodaira2023streamdiffusion,streamdiffusionv2,team2025inferix,li2026sol,chen2026longlive2,huang2025live,nvidia2026flashdreams}, and share a cluster among many streams by offloading this window to host memory, paging it, or migrating it between GPUs~\cite{jiang2026turboserve,anon2026slackserve,anon2026worldmove}.
Model-side methods manage the history inside the window by retrieving distant frames or KV entries~\cite{xiao2025worldmem,yu2025context,li2025vmem,hong2025relic,anon2026worldkv,zhang2026mosaichunk}, by evicting, pruning, or quantizing KV entries~\cite{anon2026forcingkv,anon2026futureforcing,chen2026pafukv,xiao2026decoprune,zhao2026quantwm,hu2026tempokv}, or by recaching the window from earlier latents~\cite{yang2025longlive,sun2025worldplay,krea2025realtime}.
Systems that return to earlier points either compress the KV entries of every chunk~\cite{reelcache} or replay generation from earlier inputs~\cite{anon2026fare}.
All of them treat the KV window as the unit of state and therefore give up storage, latency, or exactness (\S\ref{sec:bg-compare}).
\tool instead stores one lineage anchor per chunk, rebuilds any window from lineage anchors exactly with bounded work, and caches hidden states and window snapshots across memory tiers to speed up common rewinds.

\noindent\textbf{State reuse and recomputation.}
LLM serving systems reuse KV state across requests through paging, prefix trees, and multi-tier caches~\cite{kwon2023vllm,zheng2023sglang,gao2024cachedattention,qin2024mooncake,liu2025lmcache}, and rebuild evicted KV entries from tokens, hidden states, or layer inputs~\cite{yu2023pensieve,gao2024hcache,anon2026kvdirect,anon2026cacheflow}; tensor rematerialization~\cite{chen2016training,jain2019checkmate,kirisame2020dynamic} and record--replay~\cite{ocallahan2017engineering} likewise trade stored state for recomputation.
In LLM serving, however, the input that regenerates a KV cache is the token sequence, which the application keeps anyway.
The KV entries of a video chunk are instead written from a tensor that the model discards, and through the rolling window they depend on the entire history before the chunk; \tool logs this tensor as the lineage anchor and bounds its recomputation by model depth (\S\ref{sec:lineage-anchor}).

\noindent\textbf{Scheduling.}
Rewind scheduling is a variant of malleable task scheduling, in which each task can run on a variable number of processors~\cite{turek1992approximate,mounie1999efficient}.
Serving systems likewise split GPUs between phases with different demands, such as prefill and decode in LLM serving~\cite{zhong2024distserve}, and adapt the parallelism of each video stream to load~\cite{anon2026slackserve,qiu2026streamwise}.

\section{Conclusion}
\label{sec:conclusion}

This paper presents \tool, an inference system that makes non-linear execution a first-class capability of interactive world models, providing bitwise-exact rollback to any historical chunk boundary with restoration latency and per-chunk storage independent of history length.
\tool achieves this by opening the KV window at layer granularity: it keeps only a lineage anchor for every chunk, treats every richer form of state as a cache across GPU memory, host memory, and SSD, and co-schedules restoration with forward generation on a shared pool of GPUs.
On game exploration, driving safety testing, and robot manipulation, \tool restores every state bit for bit while lowering the mean time to first frame by up to $11\times$ and keeping $24$--$1{,}441\times$ more video history restorable than the baselines, extending interactive world models from real-time interaction to the systematic exploration of alternative futures.

\bibliographystyle{plain}
\bibliography{ref}

\end{document}